\documentclass[aps,prb,reprint,amsmath,amssymb]{revtex4-2}
\usepackage{graphicx}
\usepackage{dcolumn}
\usepackage{bm}
\usepackage[colorlinks=true,linkcolor=blue,citecolor=blue,urlcolor=blue]{hyperref}

\begin{document}

\title{Temperature-Dependent Conductivity and Activation Energies of Charged Domain Walls in Lithium Niobate Thin Films}
\author{Rui Yang}
\author{Jingjun Xu}
\author{Guoquan Zhang}
\email{zhanggq@nankai.edu.cn}
\affiliation{The MOE Key Laboratory of Weak-Light Nonlinear Photonics, School of Physics and TEDA Applied Physics Institute, Nankai University, Tianjin 300071, China}
\date{\today}

\begin{abstract}
Conductive domain walls in lithium niobate (LiNbO$_3$, LN) provide \textit{n}-type and \textit{p}-type conducting channels embedded in an otherwise insulating crystal. Here, we fabricate head-to-head (HH) and tail-to-tail (TT) domain walls in MgO-doped and congruent \textit{x}-cut lithium niobate thin films on insulator and investigate their electrical conductivity from 20 to 160~$^\circ$C. In both films, the two domain wall types differ in conductivity, activation energy, and high-temperature behavior: HH domain walls show thermally activated transport at low temperature followed by a pronounced conductivity suppression above 120~$^\circ$C, whereas TT domain walls exhibit a monotonic activated increase over the entire measured range with a larger activation energy. First-principles calculations reveal opposite band bending at the two charged domain walls, which shifts the relevant band-edge states toward the Fermi energy and favors electron or hole accumulation. The near-Fermi states are predominantly Nb-$d$ electron-like and spatially extended at the HH domain wall, but O-$p$ hole-like and more strongly localized at the TT domain wall, consistent with the larger activation energy of TT domain walls. A semiquantitative analysis shows that polarization softening reduces the compensating charge by less than 2\% between 120 and 160~$^\circ$C and therefore cannot account for the suppression of the HH doamin wall conductivity. Instead, a thermally activated redistribution of compensating charges and mobile ionic defects, such as Li vacancies and protons, which is also reflected in an irreversible conductivity loss after thermal cycling with a preserved domain structure, provides a consistent explanation. These results show that the domain wall electrostatics, the orbital character of the domain wall states, and defect compensation jointly control domain wall transport in LN thin films.
\end{abstract}
\maketitle

\section{Introduction}
Lithium niobate (LiNbO$_3$, LN) is particularly attractive because it combines uniaxial polarization~\cite{Weis1}, well-established ferroelectric-domain engineering techniques~\cite{Sun2020}, and electro-optic~\cite{Wang2018} and nonlinear-optical functionalities~\cite{ZhangComb2019,Poberaj2012,Zhu2021}. In particular, thin-film LN on insulator (LNOI) has enabled integrated photonic devices for frequency conversion~\cite{WangSHG2018,Jankowski2020} and optical modulation~\cite{Wang2018,He2019}. However, the intrinsically insulating nature of LN imposes constraints on its use in optoelectronic integration, where controllable electrical conduction is often required. In this context, conductive domain walls (CDWs) offer a promising solution: they form nanoscale conducting channels in an otherwise insulating crystal without changing its chemical composition~\cite{Seidel2009,Catalan1,Nataf1,Bednyakov2018}. Since the observation of enhanced domain wall conduction in BiFeO$_3$~\cite{Seidel2009}, CDWs have been reported in LN single crystals and thin films~\cite{Schroder2012,Werner1,Godau1,Lu1,Zhang2022} and have been exploited in nonvolatile memories, memristors, and diodes~\cite{Jiang2018,Chaudhary2020,Qian1}.

The discontinuity in polarization creates a bound charge $\sigma_b=(\mathbf P_1-\mathbf P_2)\cdot\hat{\mathbf n}$, where $\hat{\mathbf n}$ points from domain 1 to domain 2~\cite{Gureev1}. Fully charged head-to-head (HH) and tail-to-tail (TT) domain walls carry bound charge densities of $+2P_s$ and $-2P_s$, respectively, and the resulting band-edge shifts favor electron accumulation at positively charged HH domain walls and hole accumulation at negatively charged TT domain walls~\cite{Eliseev2011,Petralanda1,Verhoff1}. Because electrons are the majority carriers in LN, HH domain walls generally exhibit higher conductivity than TT domain walls~\cite{Qian1}. In contrast to conventional semiconductors or metals, the conductivity of a CDW is governed by the free carriers that screen its bound charge, and this screening can also involve trapped carriers and ionized or mobile defects~\cite{Gopalan2007,Rojac2017}. Importantly, the bound charge density, which scales with the spontaneous polarization, need not exhibit the same temperature dependence as the thermally activated free carrier density. As a result, the temperature dependence of domain wall conductivity can differ substantially from that of ordinary conductors or semiconductors.

In 2019, Tian \textit{et al.} reported metallic-like conduction at charged walls in confined BiFeO$_3$ nanoislands~\cite{Tian1}. Temperature-dependent measurements by Guyonnet \textit{et al.} revealed thermally activated conduction at domain walls in Pb(Zr$_{0.2}$Ti$_{0.8}$)O$_3$ thin films and suggested a transport mechanism involving electrode injection and hopping between defect-related trap states~\cite{Guyonnet1}. In LN thin films, Geng \textit{et al.} demonstrated domain wall-based temperature sensing over 140--500~K and reported thermally activated conduction with an activation energy of approximately 0.35~eV~\cite{Geng1}. In MgO-doped LN single crystals, Werner \textit{et al.} found activated domain wall conduction with an activation energy of 0.10~eV below 70~$^\circ$C, but an irreversible exponential decay of the wall current at higher temperatures~\cite{Werner1}. More recently, Wulfmeier \textit{et al.} observed domain wall conduction in MgO-doped LN up to 400~$^\circ$C, with two distinct activation mechanisms suggesting a change in the dominant defect- or polaron-mediated transport process~\cite{Wulfmeier1}. Despite these advances, the relationship between domain wall polarity, transport activation energies, and high-temperature conductivity in LN remains incompletely understood. A systematic comparison between HH and TT domain walls is therefore essential for elucidating their temperature-dependent microscopic transport mechanisms and exploring their potential applications in electronic devices.

In this paper, we investigate HH and TT domain walls prepared in MgO-doped and congruent \textit{x}-cut lithium niobate film on insulator (LNOI) and examine their transport between 20 and 160~$^\circ$C. In both films, the HH domain walls combine a higher conductivity with a lower activation energy, but exhibit a high-temperature suppression that is absent at the TT domain walls. First-principles calculations indicate that wall-localized band bending is the microscopic origin of the enhanced domain wall conductivity, whereas the different orbital character and spatial localization of the near-Fermi domain wall states account for the distinct activation energies of HH and TT domain walls. Furthermore, a semiquantitative analysis shows that polarization softening alone is insufficient to explain the pronounced high-temperature suppression of the HH domain wall conductivity, whereas a thermally activated redistribution of compensating charges and mobile ionic defects, such as Li vacancies and protons, can account for its magnitude.

\section{Experimental and computational methods}
\subsection{Sample fabrication and transport measurements}
The LNOI wafers (NANOLN, Jinan, China) consisted of a 600-nm-thick, 5~mol\,\% MgO-doped or nominally pure congruent \textit{x}-cut LN layer on a 2-$\mu$m-thick SiO$_2$ layer and a 500-$\mu$m-thick LN substrate. HH and TT domain walls were fabricated by lateral electric-field poling using interdigitated electrodes [Fig.~\hyperref[fig1]{\ref*{fig1}(a)}]. All electrodes were fabricated by photolithography with a DWL 66+ laser writer (Heidelberg Instruments), thermal evaporation in a PRO Line PVD 75 system (Kurt J. Lesker), and lift-off. Piezoresponse-force-microscopy (PFM) phase imaging performed with an MFP-3D Infinity system (Oxford Instruments) was used to identify inverted domains. After removal of the poling electrodes, two 50-nm-thick Cr electrodes separated by a gap $L$ and both contacting the domain walls [Figs.~\hyperref[fig1]{\ref*{fig1}(b)}--\hyperref[fig1]{\ref*{fig1}(e)}] were deposited by thermal evaporation. Current--voltage ($I$--$V$) characteristics were measured using a Keithley 6517B electrometer. Temperature-dependent measurements were carried out on a heating stage from 20 to 160~$^\circ$C in steps of 20~$^\circ$C.

\subsection{First-principles calculations}

Density-functional theory (DFT) calculations were performed using VASP~\cite{Kresse1}, the projector augmented-wave method~\cite{Blochl1}, and the Perdew--Burke--Ernzerhof (PBE) functional~\cite{Perdew1}. Valence electrons were treated as follows: Li $2s^1$, Nb $4p^64d^45s^1$, O $2s^22p^4$, and H $1s^1$. Because fully charged domain walls have a very high formation energy, the atoms in the bulk-like $+P_z$ and $-P_z$ bulk regions were fixed to preserve the domain wall configuration. Specifically, 11 atomic layers in each of the $+P_z$ and $-P_z$ domains were kept fixed, whereas the 13 atomic layers adjacent to the domain wall were fully relaxed. In addition, vacuum layers were introduced on both sides of the slab, so that each model contains a single HH or TT domain wall without interaction with the oppositely charged domain wall that would be imposed by periodic boundary conditions, and the polar surfaces were terminated with H to passivate dangling bonds. A plane-wave cutoff of 500~eV was used, and atomic coordinates were relaxed until the residual forces were below 0.01~eV~\AA$^{-1}$. The electronic convergence criterion was set to $1.0\times10^{-6}$~eV. The projected density of states (PDOS) and the electrostatic potential were calculated using a $\Gamma$-centered $11\times11\times1$ Monkhorst--Pack $k$-point mesh. The spatially resolved density of states (SDOS) was constructed by summing the atom-projected DOS within each layer parallel to the domain wall plane, with the layer positions resolved along the domain wall normal. Specifically, the SDOS was grouped into 36 O$_3$-based bins ordered along the $z$ axis, with bins 18 and 19 defining the domain-wall center. The near-Fermi weight of bin $i$ was obtained as
\begin{equation}
	w_i=\int_{E_F-\Delta E}^{E_F+\Delta E} D_i(E)\,dE,\qquad p_i=\frac{w_i}{\sum_j w_j},
	\label{weight}
\end{equation}
where $D_i(E)$ is the SDOS of bin $i$ and $p_i$ is the normalized near-Fermi weight. The spatial extent of the near-Fermi states was quantified by the width $\sigma_z$ and the participation ratio PR,
\begin{equation}
	\begin{aligned}
		\sigma_z&=\left[\sum_a q_a(z_a-\bar z)^2\right]^{1/2},
		&\bar z&=\sum_a q_a z_a,\\
		\mathrm{PR}&=\frac{1}{\sum_i p_i^2}.
	\end{aligned}
	\label{width}
\end{equation}
where $z_a$ is the actual $z$ coordinate of atom $a$ and $q_a$ is the normalized atom-resolved near-Fermi weight, with $\sum_a q_a=1$. A smaller $\sigma_z$ indicates a narrower spatial distribution, whereas a smaller PR indicates that the weight is concentrated on fewer atoms.

The energy alignment was performed in three steps. First, the bulk conduction band minimum (CBM) and valence band maximum (VBM) were obtained from the periodic bulk calculation and referenced to its cell-averaged electrostatic potential, $\bar{V}_{\mathrm{bulk}}$, yielding $\varepsilon_{c/v}=E_{c/v}^{\mathrm{bulk}}-\bar{V}_{\mathrm{bulk}}$. Second, the bulk band edges were aligned to the surface-averaged vacuum reference of the single domain LN slab using $E_{c/v}^{\mathrm{slab,vac}}=\varepsilon_{c/v}+V_{\mathrm{center}}^{\mathrm{slab}}-V_{\mathrm{vac}}^{\mathrm{slab}}$, where $V_{\mathrm{center}}^{\mathrm{slab}}$ is the electrostatic reference potential at the slab center and $V_{\mathrm{vac}}^{\mathrm{slab}}$ is the arithmetic mean of the vacuum potentials on the two sides of the slab. Third, the obtained $E_{c/v}^{\mathrm{slab,vac}}$ were combined with the band bending extracted from the SDOS or electrostatic potential calculations to determine the CBM and VBM positions at the HH and TT domain walls, respectively.

\section{Results and Discussions}
\subsection{Temperature-dependent domain wall conductivity}
\begin{figure}[htbp]
	\centering
	\includegraphics[width=\linewidth]{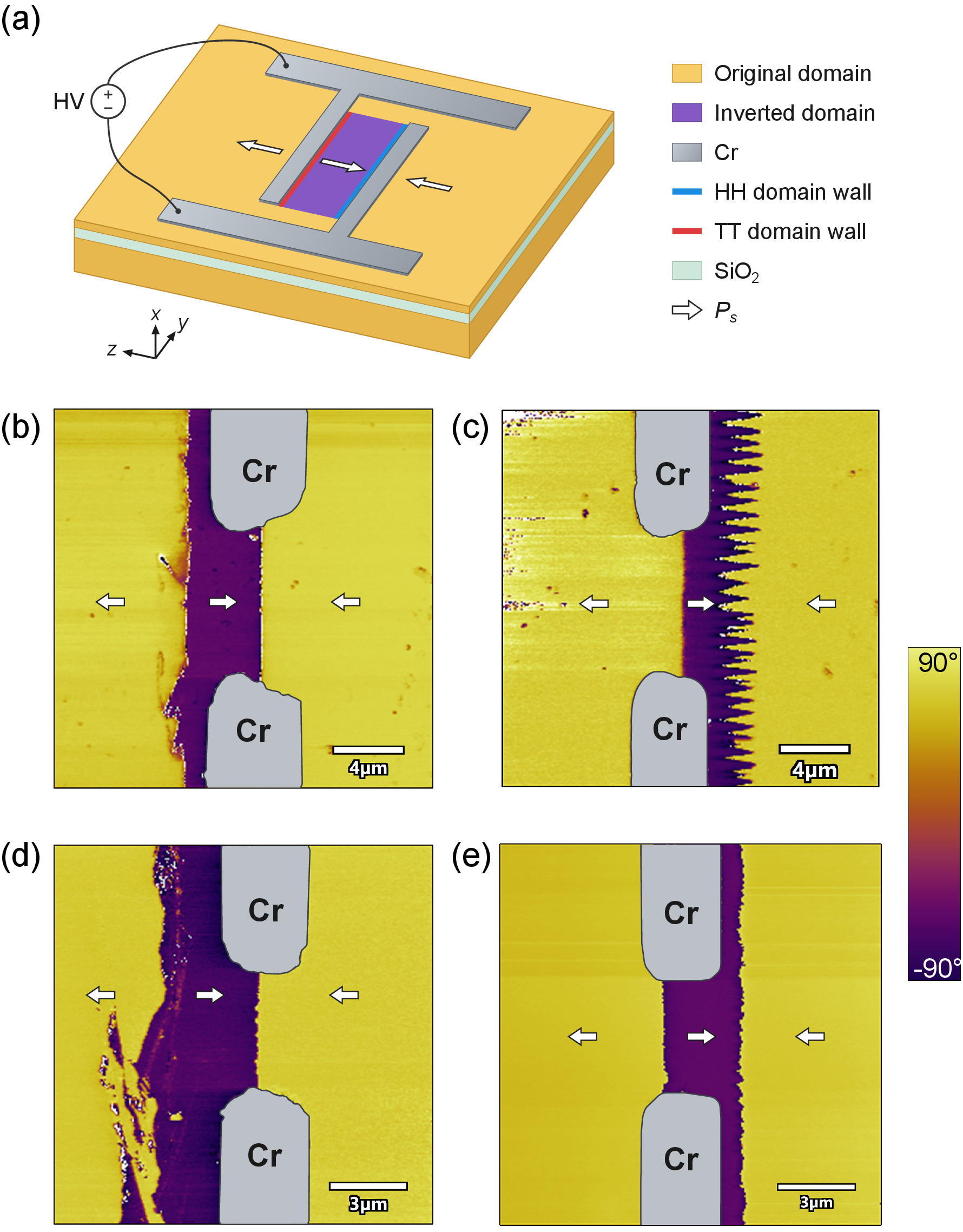}
	\caption{\label{fig1}(a) Schematic illustration of lateral electric-field poling in \textit{x}-cut LNOI.
		(b) PFM phase image of the HH domain wall in MgO-doped LN.
		(c) PFM phase image of the TT domain wall in MgO-doped LN.
		(d) PFM phase image of the HH domain wall in congruent LN.
		(e) PFM phase image of the TT domain wall in congruent LN.
		Yellow and purple regions correspond to the original and reversed polarization, respectively.
	}
\end{figure}

Figure~\hyperref[fig1]{\ref*{fig1}(a)} shows a schematic of the fabrication of HH and TT domain walls in \textit{x}-cut LNOI by applying a high voltage that produces a field exceeding the coercive field through interdigitated electrodes. Figures ~\hyperref[fig1]{\ref*{fig1}(b)} and \hyperref[fig1]{\ref*{fig1}(c)} show the PFM phase images of HH and TT domain walls in MgO-doped LNOI, respectively, whereas Figs.~\hyperref[fig1]{\ref*{fig1}(d)} and \hyperref[fig1]{\ref*{fig1}(e)} show the corresponding HH and TT domain walls in congruent LNOI. The yellow regions denote domains with the original polarization direction, while the purple regions denote domains with reversed polarization. In Figs.~\hyperref[fig1]{\ref*{fig1}(b)}--\hyperref[fig1]{\ref*{fig1}(e)}, the electrodes are placed on the HH and TT domain walls, respectively, for conductivity measurements.

\begin{figure}[htbp]
	\centering
	\includegraphics[width=\linewidth]{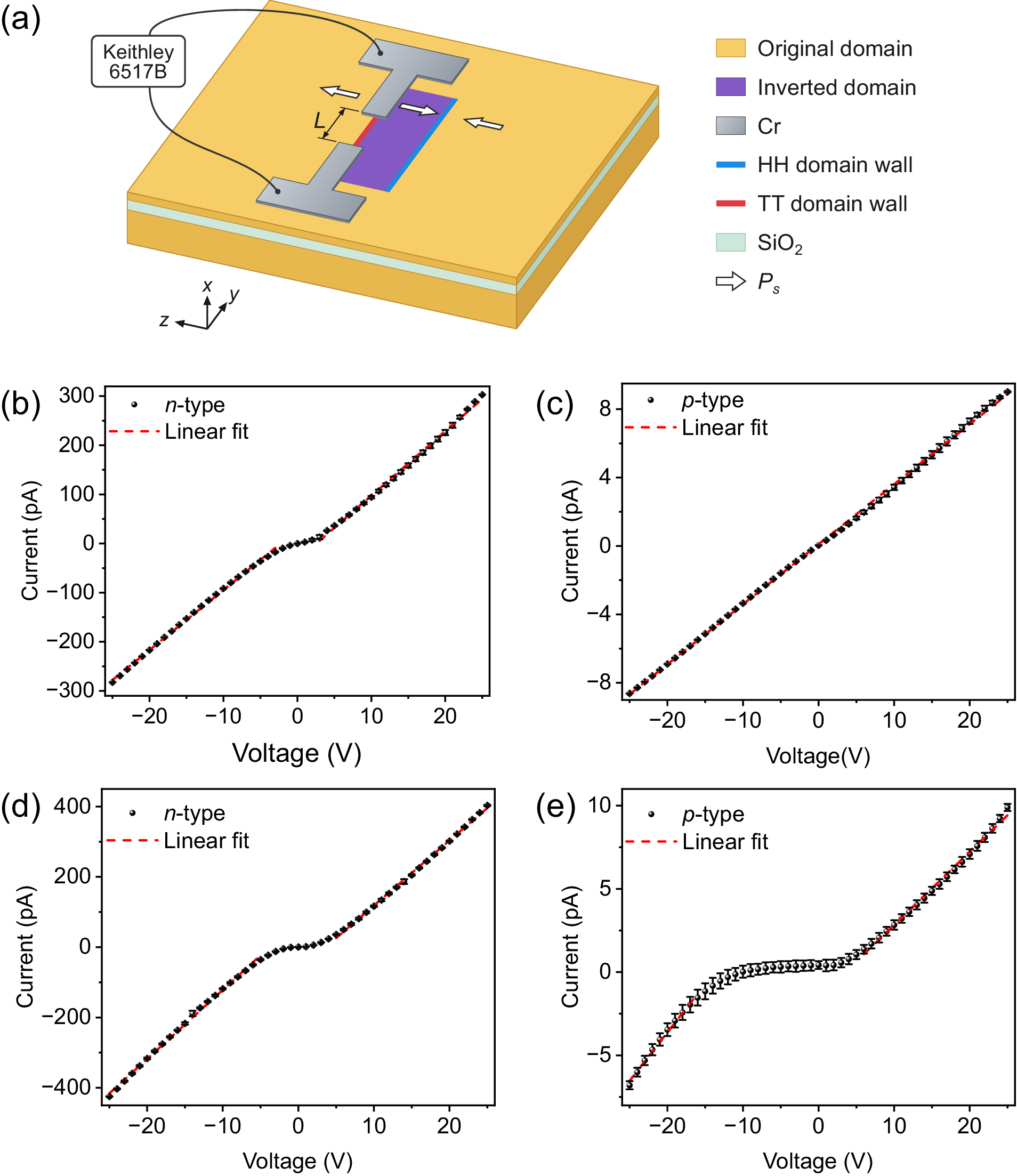}
	\caption{\label{fig2}Current-voltage (\textit{I}--\textit{V}) characteristics of domain walls measured at $20\,^{\circ}\mathrm{C}$.
		(a) Schematic illustration of the electrical measurement setup.
		(b) \textit{I}--\textit{V} characteristic of the single HH (\textit{n}-type) domain wall in MgO-doped LN.
		(c) \textit{I}--\textit{V} characteristic of the single TT (\textit{p}-type) domain wall in MgO-doped LN.
		(d) \textit{I}--\textit{V} characteristic of the single HH (\textit{n}-type) domain wall in congruent LN.
		(e) \textit{I}--\textit{V} characteristic of the single TT (\textit{p}-type) domain wall in congruent LN.
		Dashed lines are linear fits used to obtain $S_{I\text{-}V}$ in Eq.~(\ref{sigma1}).
		}
\end{figure}

Figure~\hyperref[fig2]{\ref*{fig2}(a)} schematically illustrates the measurement configuration for the \textit{I}--\textit{V} characteristics of domain walls. A 50-nm-thick Cr electrode was deposited onto the domain walls by thermal evaporation, and the current was recorded using a Keithley 6517B electrometer. Figures~\hyperref[fig2]{\ref*{fig2}(b)} and \hyperref[fig2]{\ref*{fig2}(c)} show the \textit{I}--\textit{V} characteristics of single HH and TT domain walls in MgO-doped LN, respectively. The corresponding \textit{I}--\textit{V} characteristics of single HH and TT domain walls in congruent LN are shown in Figs.~\hyperref[fig2]{\ref*{fig2}(d)} and \hyperref[fig2]{\ref*{fig2}(e)}, respectively.
The conductivity of HH and TT domain walls was calculated using
\begin{equation}
\sigma = \frac{S_{I\text{-}V}L}{A_{\mathrm{DW}}},
\label{sigma1}
\end{equation}
where $S_{I\text{-}V}$ is the slope obtained from the linear fit to the corresponding \textit{I}--\textit{V} curve, $L$ is the gap distance between the two electrodes, and $A_{\mathrm{DW}}$ is the cross-sectional area of the measured domain wall, estimated as the product of the domain wall width, 10 nm, and the domain wall depth, 600 nm. For MgO-doped LN, the conductivities of HH and TT domain walls are $\sigma_e = 2.026 \times 10^{-4}\ \Omega^{-1}\,\mathrm{cm}^{-1}$ and $\sigma_h = 5.031 \times 10^{-6}\ \Omega^{-1}\,\mathrm{cm}^{-1}$, respectively. For congruent LN, the corresponding conductivities are $\sigma_e = 1.433 \times 10^{-4}\ \Omega^{-1}\,\mathrm{cm}^{-1}$ for HH domain walls and $\sigma_h = 3.283 \times 10^{-6}\ \Omega^{-1}\,\mathrm{cm}^{-1}$ for TT domain walls. The comparable conductivities obtained in MgO-doped and congruent LN indicate that both films support similar HH and TT conducting domain wall transport at room temperature. This similarity suggests that the conductivity enhancement is set primarily by the bound charge of the domain walls, which is common to both compositions. However, this does not rule out the role of defects such as Nb antisites, Li vacancies, and protons~\cite{Volk2008}. In Sec.~\ref{secb}, we therefore use a defect-free LN model only to isolate the intrinsic electrostatic effect of the bound charge on the electronic structure of HH and TT domain walls. The measured conductivities are also consistent with those reported for 90$^\circ$ conducting domain walls in Ref.~\cite{Qian1}. In both MgO-doped and congruent LN, the HH domain walls exhibit significantly higher conductivity than the TT domain walls. This contrast can be attributed to the different screening carriers: positive bound charges at HH domain walls are screened by free electrons, whereas negative bound charges at TT domain walls are screened by holes. Since the concentration of free electrons in LN is much higher than that of free holes, HH domain walls exhibit higher conductivity.

We then investigated the temperature dependence of the conductivity of LN domain walls. The LN thin films were placed on a heating stage, and the conductivity of HH and TT domain walls was measured at different temperatures in the range from 20 to 160~$^\circ$C using the setup shown in Fig.~\hyperref[fig2]{\ref*{fig2}(a)}. In conventional semiconductors, the conductivity in general increases with increasing temperature because of thermally activated carriers, whereas the conductivity predicted by the widely accepted quasi-two-dimensional electron gas model for CDWs decreases with increasing temperature~\cite{Sluka1, Tian1, Verhoff1}. Experimentally, however, thermally activated transport has been reported for conducting LN domain walls below approximately 70~$^\circ$C~\cite{Werner1}. Our measurements over a broader temperature range reveal behavior that cannot be described by either limiting case alone. Moreover, the two types of domain walls show distinct temperature dependences of conductivity.

\begin{figure}[htbp]
	\centering
	\includegraphics[width=\linewidth]{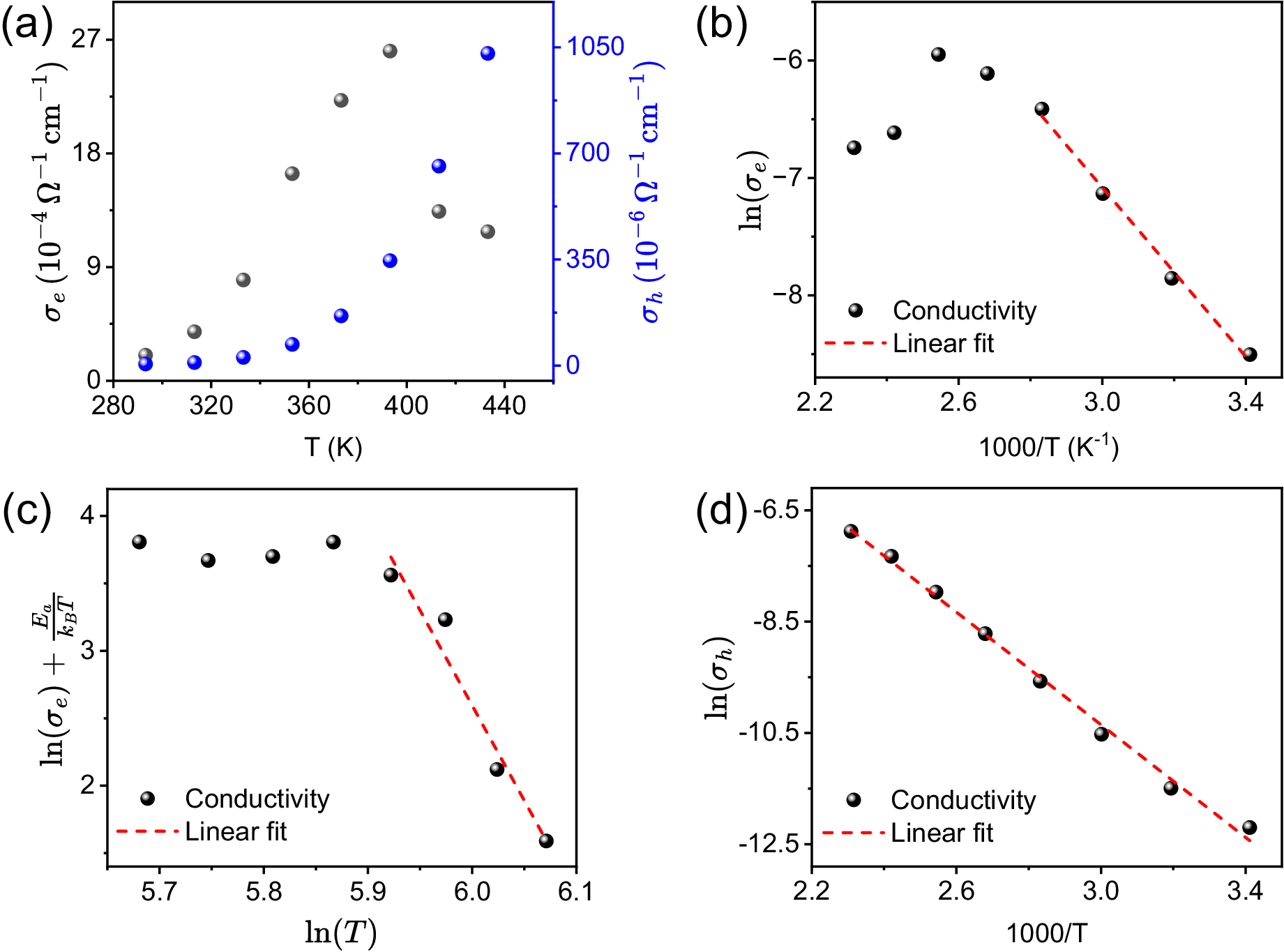}
	\caption{\label{fig3} Transport in MgO-doped LN. (a) Temperature dependence of the conductivity of HH and TT domain walls.
		(b) Arrhenius fit to the low-temperature conductivity of HH domain walls (20--80~$^\circ$C).
		(c) Fit of Eq.~(\ref{sigma3}) to the high-temperature conductivity of HH domain walls (100--160~$^\circ$C).
		(d) Arrhenius fit to the conductivity of TT domain walls.
	}
\end{figure}

\begin{figure}[htbp]
	\centering
	\includegraphics[width=\linewidth]{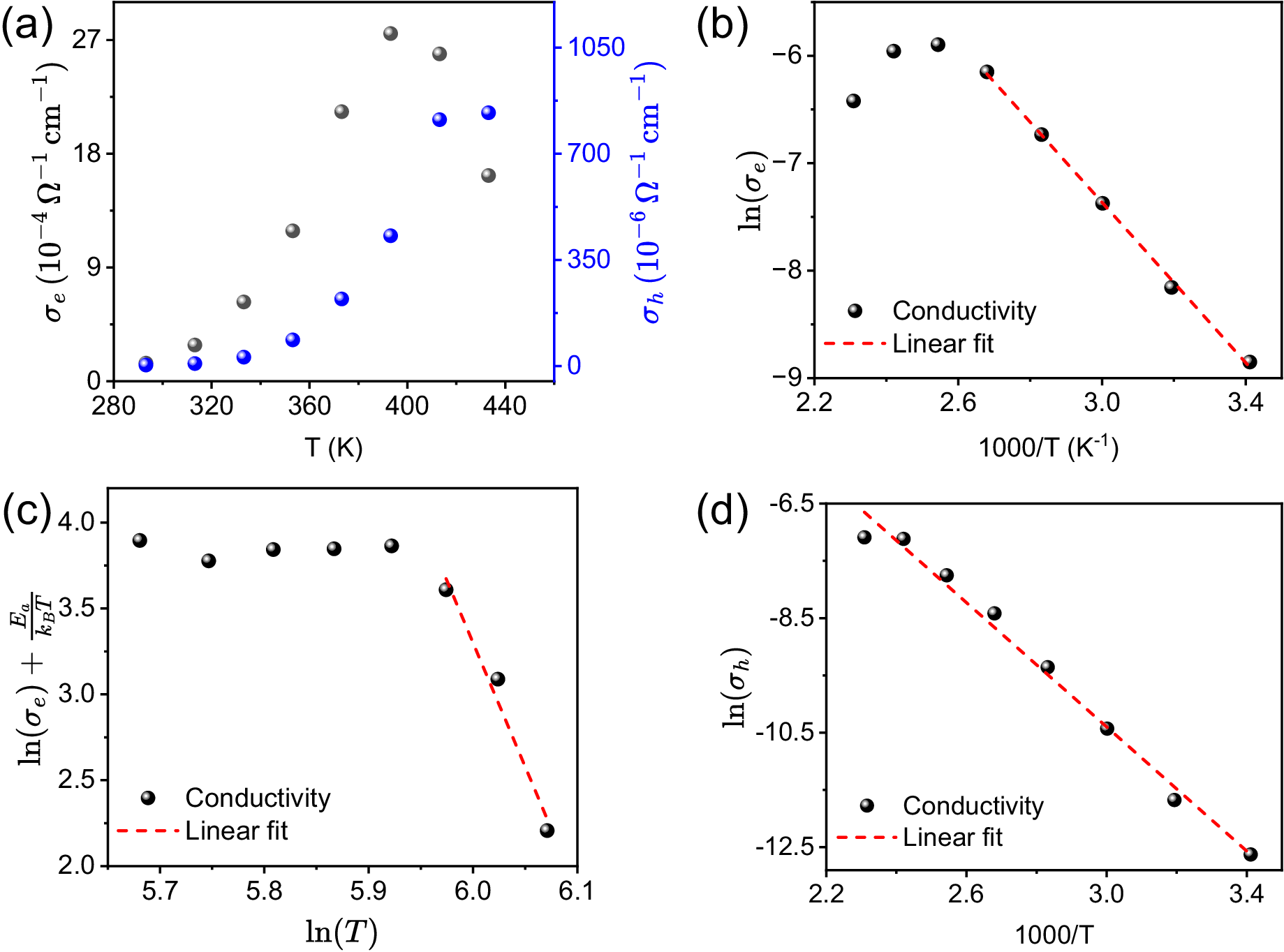}
	\caption{\label{fig4} Transport in congruent LN. (a) Temperature dependence of the conductivity of HH and TT domain walls.
		(b) Arrhenius fit to the low-temperature conductivity of HH domain walls (20--100~$^\circ$C).
		(c) Fit of Eq.~(\ref{sigma3}) to the high-temperature conductivity of HH domain walls (120--160~$^\circ$C).
		(d) Arrhenius fit to the conductivity of TT domain walls.
	}
\end{figure}

Figure~\hyperref[fig3]{\ref*{fig3}(a)} shows that the conductivity of the HH domain walls in MgO-doped LN increases with increasing temperature from 20 to 120~$^\circ$C, consistent with thermally activated transport, and then drops sharply above 120~$^\circ$C. In contrast, the conductivity of the TT domain walls increases monotonically over the entire temperature range from 20 to 160~$^\circ$C. The corresponding measurements for congruent LN are shown in Fig.~\ref{fig4}. To elucidate the origin of the distinct temperature-dependent conductivity of the two types of domain walls, we analyzed the transport behavior using the Arrhenius relation,
\begin{equation}
\sigma = \sigma_0 \exp\left(-\frac{E_a}{k_B T}\right),
\label{sigma2}
\end{equation}
from which the activation energies were extracted. As shown in Fig.~\hyperref[fig3]{\ref*{fig3}(b)}, the HH domain walls exhibit a linear relationship in the Arrhenius plot over the temperature range from 20 to 80~$^\circ$C, indicating that the transport in this regime is thermally activated. The activation energy obtained from the fit is 0.311~eV. We further fitted the conductivity of the HH domain walls in the temperature range of 100--160~$^\circ$C using~\cite{Epstein1977}
\begin{equation}
\sigma(T) = \sigma_0\, T^{-m}\, \exp\!\left(-\frac{E_a}{k_B T}\right),
\label{sigma3}
\end{equation}
as shown in Fig.~\hyperref[fig3]{\ref*{fig3}(c)}. The exponential factor describes the thermal excitation of carriers over the barrier $E_a$ and is identical to that in Eq.~(\ref{sigma2}); fixing $E_a$ therefore assumes that the activation barrier itself is not altered at high temperature. The factor $T^{-m}$ accounts for the temperature dependence of the prefactor $\sigma_0 T^{-m} \propto e\,n_{\mathrm{eff}}\,\mu$, where $n_{\mathrm{eff}}$ is the effective density of carriers participating in transport along the domain wall and $\mu$ is their mobility. In Ref.~\cite{Epstein1977}, where this form was used to describe quasi-one-dimensional organic semiconductors, $T^{-m}$ reflects a strongly temperature-dependent carrier mobility governed by carrier--lattice interactions. For common scattering mechanisms, $m$ is of order unity, e.g., $\mu\propto T^{-3/2}$ for acoustic-phonon-limited band transport. The extracted exponent is as large as $m = 14.111$, far exceeding the values normally associated with a conductivity decrease caused primarily by the temperature dependence of carrier mobility. This indicates that the rapid suppression of conductivity at high temperature is unlikely to originate from ordinary mobility degradation alone, but is more likely associated with a substantial reduction in the effective carrier population participating in domain wall conduction. These results suggest a strong weakening of the conductive channel at high temperatures, possibly accompanied by a partial loss of the quasi-two-dimensional conductive character of the domain wall. This behavior may be attributed to a redistribution of the compensating charges. Because the positive bound charge at HH domain wall is compensated by free electrons, thermally activated migration of negatively charged defects such as Li vacancies toward the domain wall may replace a part of the electronic compensation at high temperatures~\cite{Gopalan2007,Rojac2017}. The resulting reduction in the concentration of free electrons would lead to a suppression of the HH domain wall conductivity. In contrast, the conductivity of the TT domain walls shows a monotonic thermally activated increase with temperature. As shown in Fig.~\hyperref[fig3]{\ref*{fig3}(d)}, the Arrhenius plot is well fitted by a single linear relationship, yielding an activation energy of 0.436~eV. The larger activation energy relative to that of the HH domain walls further suggests that the transport mechanisms of the two types of domain walls are different, which is consistent with electron-dominated conduction at the HH domain walls and hole-dominated conduction at the TT domain walls.

For congruent LN, the low-temperature HH domain wall Arrhenius fit (20--100~$^\circ$C) yields $E_a=0.322$~eV [Fig.~\hyperref[fig4]{\ref*{fig4}(b)}], and the high-temperature fit to Eq.~(\ref{sigma3}) (120--160~$^\circ$C) gives $m=14.442$ [Fig.~\hyperref[fig4]{\ref*{fig4}(c)}]. The TT domain wall Arrhenius fit yields $E_a=0.467$~eV [Fig.~\hyperref[fig4]{\ref*{fig4}(d)}]. Thus, the activation energy is higher for TT domain walls than for HH domain walls in both MgO-doped and congruent LN, while the similar HH domain wall prefactor exponents indicate comparably strong high-temperature suppression. The similar behavior of the two compositions indicates that these transport characteristics are common to HH and TT domain walls in LN thin films, although the composition-dependent defects can still affect the compensation of the domain walls, as shown by the irreversible degradation discussed below.

\begin{figure}[htbp]
	\centering
	\includegraphics[width=\linewidth]{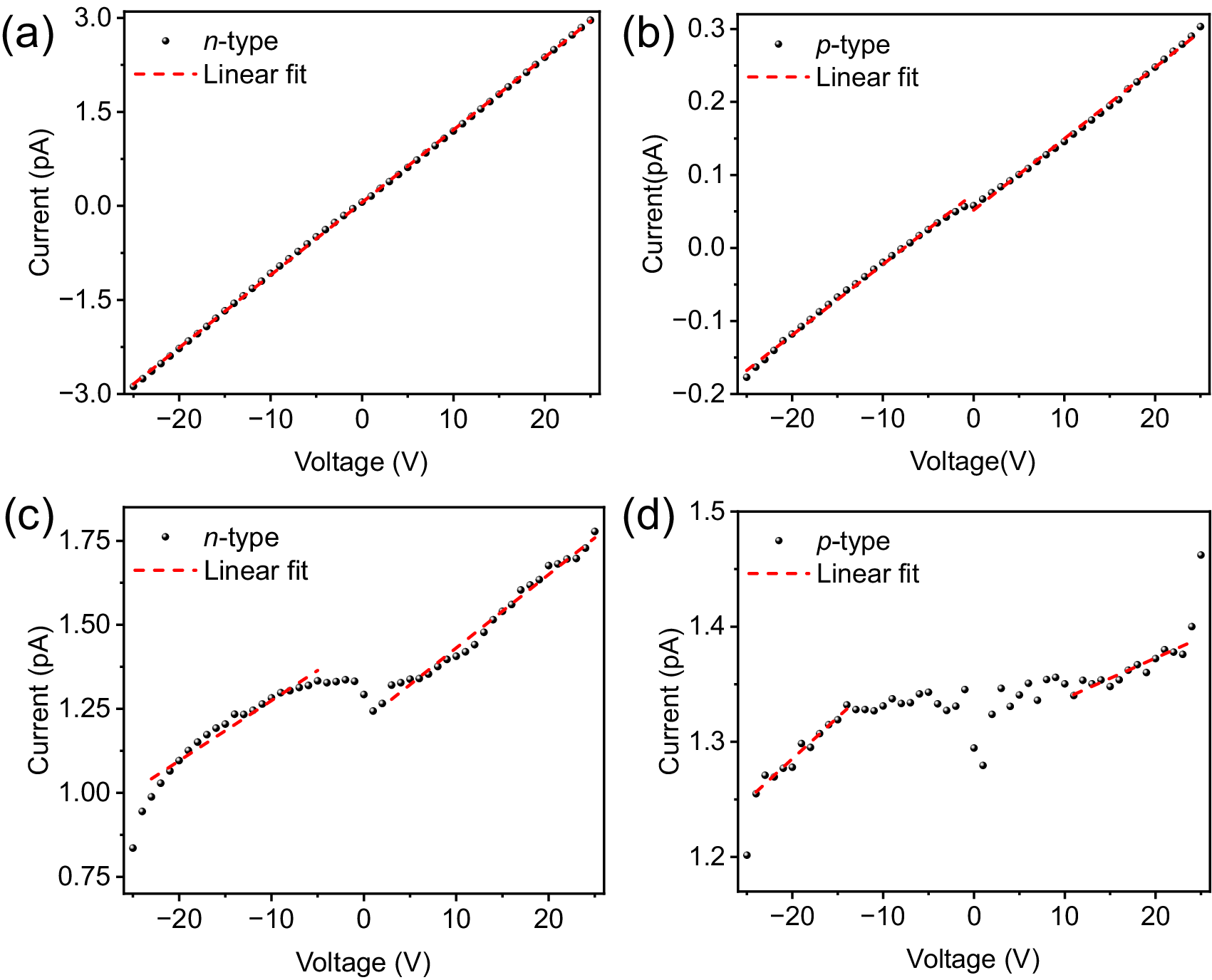}
	\caption{\label{fig5}$I$--$V$ characteristics measured at 20~$^\circ$C after the heating measurements. (a) HH (\textit{n}-type) domain wall in MgO-doped LN.
		(b) TT (\textit{p}-type) domain wall in MgO-doped LN.
		(c) HH (\textit{n}-type) domain wall in congruent LN.
		(d) TT (\textit{p}-type) domain wall in congruent LN.
	}
\end{figure}

It is worth noting that the domain wall conductivity is irreversibly degraded after the heating measurements. Figures~\hyperref[fig5]{\ref*{fig5}(a)}--\hyperref[fig5]{\ref*{fig5}(d)} show the $I$--$V$ characteristics measured at 20~$^\circ$C after heating and subsequent cooling. The corresponding conductivities are $\sigma_e = 1.789 \times 10^{-6}\ \Omega^{-1}\,\mathrm{cm}^{-1}$ and $\sigma_h = 1.401 \times 10^{-7}\ \Omega^{-1}\,\mathrm{cm}^{-1}$ for MgO-doped LN, respectively, which are approximately two orders of magnitude lower than those in the initial state before heating. For congruent LN, the HH and TT domain wall conductivities are $\sigma_e = 1.593 \times 10^{-7}\ \Omega^{-1}\,\mathrm{cm}^{-1}$ and $\sigma_h = 5.379 \times 10^{-8}\ \Omega^{-1}\,\mathrm{cm}^{-1}$,
respectively. In contrast, the PFM images remain essentially unchanged after heating measurements, indicating that both the domain wall positions and the ferroelectric domain configuration are preserved. This comparison indicates that the irreversible degradation is not associated with a structural destruction of the written domain pattern, but rather with a modification of the compensation of the domain wall bound charge. A plausible explanation is that heating alters the distribution of defects, trapped charges, or screening charges at the domain walls, thereby weakening the carrier accumulation required for conductive transport. As a result, the domain walls remain structurally intact, while their conductivity is strongly suppressed after heating.

\subsection{First-principles calculations of charged domain walls}
\label{secb}

\begin{figure*}[tp]
	\centering
	\includegraphics[width=\textwidth]{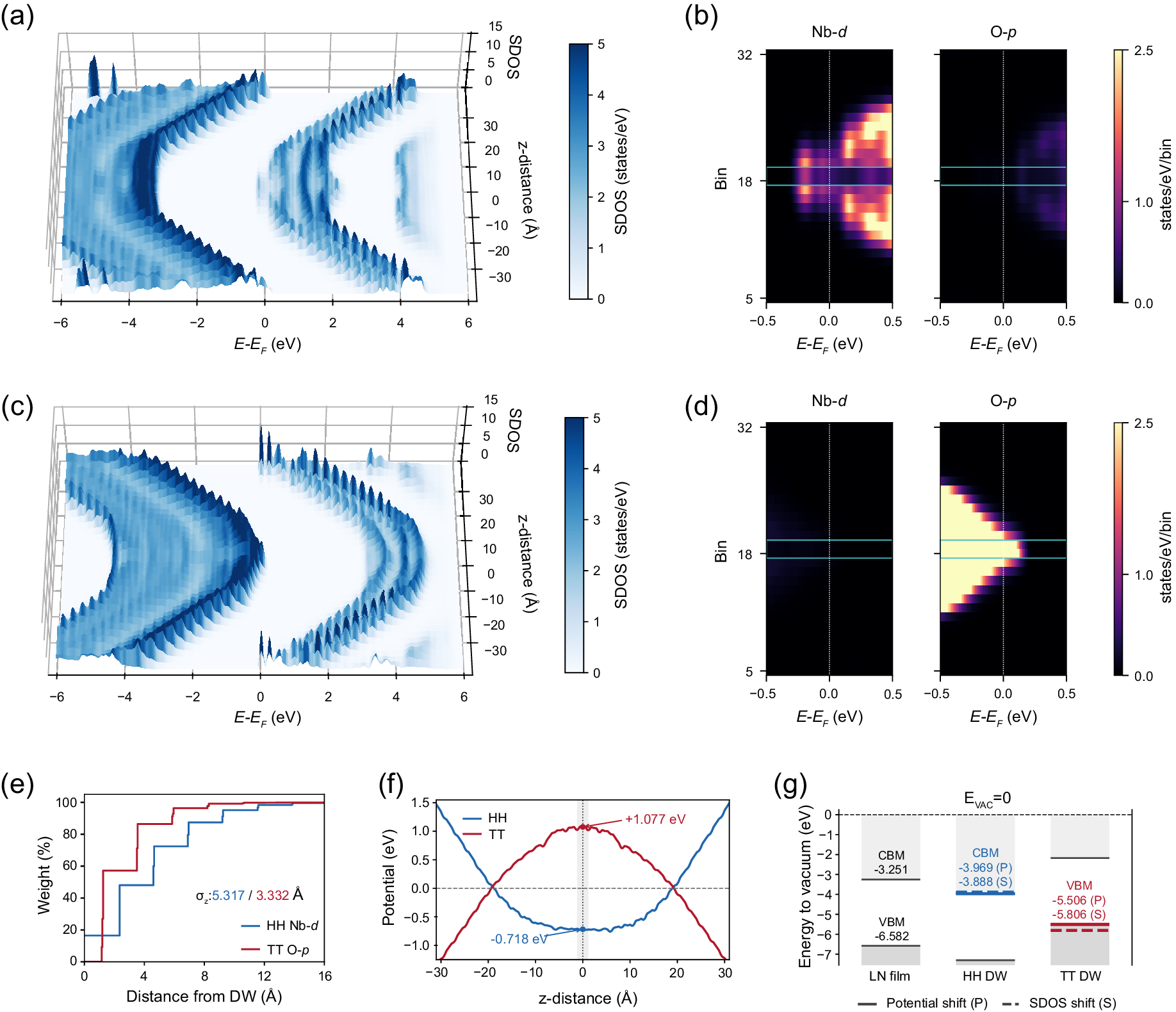}
	\caption{\label{fig6}Band bending at charged domain walls.
		(a) Layer-resolved SDOS of the HH domain wall and (b) its near-Fermi species decomposition.
		(c) Layer-resolved SDOS of the TT domain wall and (d) its near-Fermi species decomposition.
		Energies in (a)--(d) are referenced to $E_F$, and the wall center is marked by layers 18/19.
		(e) Cumulative near-Fermi orbital weight as a function of domain wall normal distance.
		(f) Macroscopically averaged electrostatic potentials relative to the wall fixed reference layers 8--11 and 25--28. The HH and TT shifts are $-0.718$ and $+1.077$~eV, respectively.
		(g) Surface-averaged vacuum alignment of band edge. Solid lines denote local domain wall edges obtained from the potential shifts; dashed lines denote the SDOS estimates.}
\end{figure*}

We further investigated the origin of the different activation energies of the HH and TT domain walls using first-principles calculations. In both relaxed HH and TT domain wall structures, the domain wall is located in the central layer. The corresponding SDOS maps show opposite band bending [Figs.~\hyperref[fig6]{\ref*{fig6}(a)} and \hyperref[fig6]{\ref*{fig6}(c)}], with downward band bending at the HH domain wall and upward band bending at the TT domain wall lowering the electron and hole potential energies, respectively, at the domain wall and thereby favoring their accumulation. At the HH center, the conduction-like states extend below $E_F$, whereas at the TT center, the valence-like states extend above $E_F$. This opposite band bending is therefore the common origin of the enhanced conductivity of both domain wall types relative to the insulating bulk, because it creates localized electron (HH) or hole (TT) states near $E_F$. However, since near-Fermi states appear at both domain walls in the static calculation, band bending alone does not explain why TT domain walls exhibit a larger activation energy. This difference may instead be related to the orbital character, spatial extent, and absolute energy of the near-Fermi states.

The near-Fermi weight is concentrated around the charged walls rather than distributed throughout the film. Figure~\hyperref[fig6]{\ref*{fig6}(b)} shows that Nb contributes 85.060\% of the central-bin HH weight within $E_F\pm0.1$~eV, and Nb-$d$ alone contributes 84.437\%. For the TT case, the corresponding O and O-$p$ contributions are 98.748\% and 98.684\%, respectively [Fig.~\hyperref[fig6]{\ref*{fig6}(d)}]. The SDOS of the HH domain wall also exhibits a feature approximately 0.2~eV below $E_F$, in agreement with the state reported in Ref.~\cite{Verhoff1}. However, this occupied feature does not appear to be directly related to the measured activation energies. The layer distribution of the near-Fermi weight also reflects the different degrees of localization of the HH and TT domain wall states. After normalizing the HH Nb-$d$ and TT O-$p$ weights separately over bins 5--32, bins 18 and 19 together account for 16.466\% and 57.209\% of the respective totals. The corresponding fractions for bins 17--20 are 48.029\% and 86.464\%. Figure~\hyperref[fig6]{\ref*{fig6}(e)} shows the cumulative distributions of these orbital weights as functions of the absolute distance from the domain wall center. Using the atomic coordinates in Eq.~(\ref{width}), the widths are $\sigma_z^{\rm HH}=5.317$~\AA{} and $\sigma_z^{\rm TT}=3.332$~\AA. The participation ratios are 9.257 and 4.708. Changing the energy half-window $\Delta E$ from 0.05 to 0.20~eV gives atomic-coordinate widths of 4.929--6.348~\AA{} for HH and 3.162--3.985~\AA{} for TT cases. Three different measures thus consistently show that the TT near-Fermi states are more strongly confined than the HH states: the fraction of the weight in the two central bins is larger by a factor of 3.5 (57.209\% versus 16.466\%), $\sigma_z$ is smaller by a factor of 1.6, and PR is smaller by a factor of 2.0, i.e., the TT weight resides on roughly half as many atoms. Stronger localization is expected to favor carrier self-trapping and hence thermally activated transport with a higher activation energy than at the HH domain wall. The orbital character points in the same direction: in LN, excess electrons in Nb-$4d$ states can exist as free Nb$_{\mathrm{Nb}}^{4+}$ small polarons that hop between regular Nb sites, whereas holes in O-$2p$ states are known mainly as bound O$^{-}$ small polarons~\cite{Schirmer2009,Imlau2015}. We therefore expect hole transport at the TT domain wall to be more strongly hindered than electron transport at the HH domain wall. The more strongly localized O-$p$ states at the TT domain wall are thus consistent with its larger activation energy compared with the more spatially extended Nb-$d$ states at the HH domain wall.

Figure~\hyperref[fig6]{\ref*{fig6}(f)} shows the macroscopically averaged electrostatic potentials after referencing each wall cell to layers 8--11 and 25--28. The HH domain wall forms a local potential minimum, with an electrostatic potential shift of $-0.718$~eV, whereas the TT domain wall forms a local potential maximum, with a shift of $+1.077$~eV, favoring electron and hole compensation, respectively. An independent SDOS-based band-edge analysis gives an HH CBM-like shift of $-0.637$~eV and a TT VBM-like shift of $+0.776$~eV at a threshold of 0.10~states~eV$^{-1}$~layer$^{-1}$. Varying the threshold from 0.05 to 0.20 states~eV$^{-1}$~layer$^{-1}$ gives shift magnitudes of 0.587--0.734~eV for HH and 0.720--0.836~eV for TT cases. The electrostatic potential-based and SDOS-based analyses yield similar band-shift trends.

The bulk calculation gives a band gap of 3.331~eV, with the VBM and CBM at 1.106 and 4.438~eV relative to a bulk average potential of approximately zero. The single-domain film has vacuum plateaus of 5.016 and 8.002~eV on its two polar surfaces, an average vacuum level of 6.509~eV, and a center potential of $-1.180$~eV. Averaging the two vacuum levels nevertheless provides the semiquantitative reference $E_V=-6.582$~eV and $E_C=-3.251$~eV for the present surface model [Fig.~\hyperref[fig6]{\ref*{fig6}(g)}]. Combining this surface-averaged reference with the two local-shift definitions gives a HH domain wall CBM of $-3.969$~eV from the electrostatic potential and $-3.888$~eV from the SDOS. The corresponding TT domain wall VBM estimates are $-5.506$ and $-5.806$~eV, respectively. The HH downshift therefore indicates an increased local electron-affinity tendency and favors electron accumulation. The TT VBM is shifted upward relative to the LN reference, favoring hole accumulation at the charged wall, but remains more than 5.5~eV below vacuum in this surface-averaged model. Together with its O-$p$ character, this relatively deep valence edge is qualitatively consistent with the recognized difficulty of producing mobile holes in oxides~\cite{Zunger2003,WeiDoping1}. These factors are consistent with the higher activation energy of TT domain walls compared with the HH domain walls.

In summary, the first-principles results show that, whereas HH domain walls accommodate electrons in Nb-$d$-derived states at a lowered CBM, TT domain walls host almost purely O-$p$-derived, more strongly localized hole states at a deep-lying VBM. Although static DFT calculations do not yield activation energies directly, we attribute the 0.125--0.145~eV higher activation energy measured at TT domain walls to these hole states.

\subsection{High-temperature conductivity suppression at HH domain walls}
\label{secc}

\begin{figure*}[tp]
	\centering
	\includegraphics[width=\textwidth]{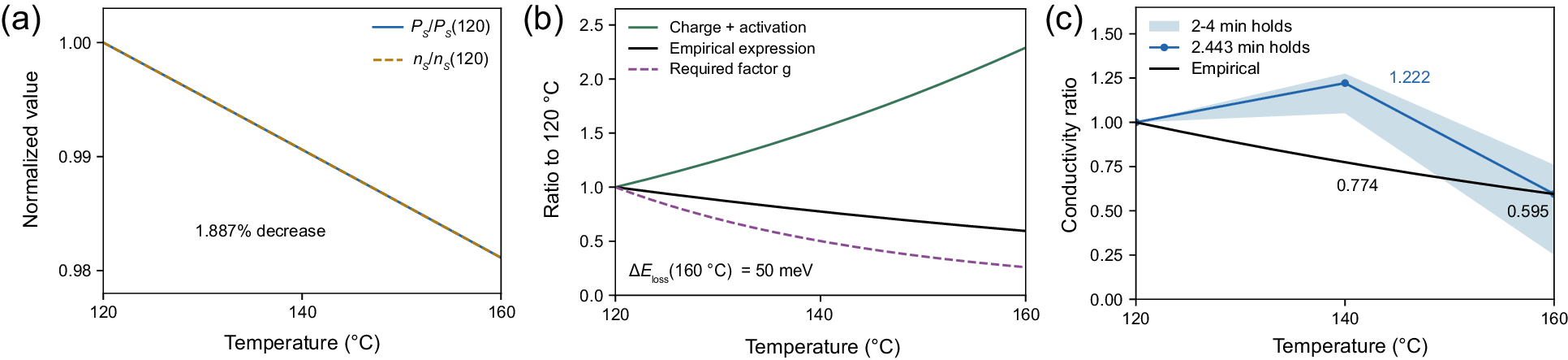}
	\caption{\label{fig7}Semiquantitative analysis of polarization softening and thermally activated channel reconfiguration as the origin of the high-temperature HH conductivity suppression.
		(a) LGD polarization and ideal fully compensating charge density, normalized at 120~$^\circ$C.
		(b) Comparison of the empirical HH conductivity fit, the LGD-Arrhenius baseline $\sigma_{\mathrm{base}}\propto n_s\exp(-E_a/k_BT)$, and the effective connected-channel factor defined as their ratio.
		(c) Conductivity obtained by multiplying the LGD-Arrhenius baseline by the remaining channel fraction from $dg/dt=-g/\tau(T)$. The lifetime follows the literature parameters $E_m=1.2$~eV and $\tau(130\,^\circ\mathrm{C})=0.40$~h~\cite{Werner1}. The shaded region covers 2--4~min at each of the 140 and 160~$^\circ$C measurement points, and the solid kinetic curve uses 2.575~min. All quantities are normalized after the 120~$^\circ$C point.}
\end{figure*}

The static, zero-temperature DFT calculations above cannot account for the suppression of the HH conductivity above 120~$^\circ$C. We therefore first estimate the contribution of polarization softening. Because $P_s$ decreases with increasing temperature, we adopt the mean-field Landau--Ginzburg--Devonshire (LGD) form of the spontaneous polarization~\cite{Scrymgeour2005},
\begin{equation}
	P_s(T)=P_0\sqrt{\frac{T_C-T}{T_C-T_r}},
	\label{eq4}
\end{equation}
where $P_0=0.72$~C~m$^{-2}$, $T_r=298.15$~K, and $T_C=1463.15$~K. This relation is used to estimate the magnitude of the conductivity reduction arising solely from the decrease in $P_s$. For ideal full electronic compensation of a fully charged domain wall, the compensating sheet carrier density satisfies $n_s=2P_s/e$. Between 120~$^\circ$C and 160~$^\circ$C, $P_s$ decreases from 0.690~C~m$^{-2}$ to 0.677~C~m$^{-2}$, while $n_s$ decreases from $8.614\times10^{14}$~cm$^{-2}$ to $8.451\times10^{14}$~cm$^{-2}$, corresponding to a reduction of only 1.887\% [Fig.~\hyperref[fig7]{\ref*{fig7}(a)}]. Therefore, the decrease in $P_s$ alone cannot account for the high-temperature suppression of the HH domain wall conductivity.

In contrast, the empirical high-temperature expression with $E_a=0.311$~eV and $m=14.111$ gives $\sigma(160\,^\circ\mathrm{C})/\sigma(120\,^\circ\mathrm{C})=0.595$, whereas a density-only baseline, $\sigma_{\mathrm{base}}\propto n_s\exp(-E_a/k_BT)$, predicts an increase by a factor of 2.290 [Fig.~\hyperref[fig7]{\ref*{fig7}(b)}]. Their ratio requires an effective connected-channel factor $g=0.260$, i.e., a 74.029\% loss. Equivalently, the exponential transport response converts this factor into an additional effective loss scale $\Delta E_{\mathrm{loss}}=-k_BT\ln g=50$~meV at 160~$^\circ$C. This energy scale is sufficient to produce a nearly fourfold suppression, but it is not a microscopic migration barrier.

As shown in Sec.~\ref{secb}, the HH channel relies on a pronounced polarization-driven potential minimum and on its localized electronic compensation, and is therefore sensitive to any change in the type of compensation. For the HH domain wall, the compensating negative charge can be written as
\begin{equation}
	e\, n_{\rm mob}+\sigma_{\rm trap}+\sigma_{\rm ion}\simeq2P_s,
	\label{e}
\end{equation}
where $e n_{\rm mob}$ is the negative charge carried by mobile electrons, whereas $\sigma_{\rm trap}$ and $\sigma_{\rm ion}$ denote the charge densities associated with trapped carriers and ionic or charged-defect compensation, respectively. Because the total compensating charge is fixed by $2P_s$, any thermally activated increase of $\sigma_{\rm trap}+\sigma_{\rm ion}$ necessarily reduces $n_{\rm mob}$. Redistribution of screening charge or mobile defects can therefore weaken this channel without erasing the domain wall, consistent with the irreversible conductivity loss but preserved PFM contrast after thermal cycling.

A kinetic estimate suggests a plausible origin for the high-temperature suppression of the HH domain wall conductivity. Werner \textit{et al.} observed irreversible exponential current decay, $J(t)/J(0)=\exp[-t/\tau(T)]$, above 70~$^\circ$C at HH positively charged domain walls in MgO-doped LN single crystals and obtained a lifetime activation energy $E_m=1.2\pm0.1$~eV, consistent with ionic migration~\cite{Werner1}. Taking their reported $\tau(130\,^\circ\mathrm{C})\simeq0.400$~h gives $\tau=57.780$, 10.402, and 2.194~min at 120, 140, and 160~$^\circ$C, respectively. For the rate equation $dg/dt=-g/\tau(T)$, a 2.443-min acquisition at each of the 140 and 160~$^\circ$C points yields $g(160\,^\circ\mathrm{C})=0.260$ and hence $\sigma(160\,^\circ\mathrm{C})/\sigma(120\,^\circ\mathrm{C})=2.290\times0.260=0.595$ [Fig.~\hyperref[fig7]{\ref*{fig7}(c)}]. The assumed relevant 2--4 min interval spans $g$=0.110--0.332, showing a trend consistent with the empirical expression. Slow compensation or conducting-channel reconfiguration is therefore a plausible source of the large suppression. Within this mechanism, the small decrease in $P_s$ plays at most a secondary role, while thermally activated ionic or charged-defect redistribution modifies the concentration of effective free carriers, thereby depopulating or interrupting the Nb-$d$ channel.

A compensation mechanism can explain why the conductivity does not recover after the samples are cooled back to room temperature. The activation energy $E_m=1.2\pm0.1$~eV of the irreversible current decay~\cite{Werner1} lies between the values reported for proton (H$^+$) migration in LN, about 1.0~eV between 30 and 180~$^\circ$C~\cite{Yang2001}, and for Li migration mediated by Li vacancies, 1.33~eV between approximately 106 and 250~$^\circ$C~\cite{Huger2014}. This suggests that H$^+$ ions and Li vacancies (V$_{\mathrm{Li}}^{-}$) are the most likely mobile species in the present temperature range. Because the bound charges of HH and TT domain walls have opposite signs, this redistribution involves oppositely charged species at the two domain wall types. At HH domain walls, where $+2P_s$ is compensated by negative charge [Eq.~(\ref{e})], $\sigma_{\rm ion}$ increases when V$_{\mathrm{Li}}^{-}$ accumulate at the wall (i.e., Li$^+$ ions migrate away from it) and when positive mobile ions such as H$^+$ are expelled from the wall region. Moreover, electrons can be captured at Nb$_{\mathrm{Li}}$ antisites, forming immobile bound Nb$_{\mathrm{Li}}^{4+}$ small polarons or Nb$_{\mathrm{Li}}^{4+}$--Nb$_{\mathrm{Nb}}^{4+}$ bipolarons~\cite{Schirmer2009}, which increases $\sigma_{\rm trap}$. At TT domain walls, the bound charge $-2P_s$ must instead be compensated by positive charge,
\begin{equation}
	e\, p_{\rm mob}+\sigma^{+}_{\rm trap}+\sigma^{+}_{\rm ion}\simeq2P_s,
	\label{eTT}
\end{equation}
where $p_{\rm mob}$ is the sheet density of mobile holes, and $\sigma^{+}_{\rm trap}$ and $\sigma^{+}_{\rm ion}$ are the positive charge densities associated with trapped holes and with ionic or charged-defect compensation, respectively. The roles of the ionic species are therefore reversed: H$^+$ (and Li$^+$) ions are attracted to the TT wall, V$_{\mathrm{Li}}^{-}$ are repelled from it, and holes can be captured as bound O$^-$ small polarons~\cite{Imlau2015}. In both cases, the mobile-carrier term, $e\,n_{\rm mob}$ in Eq.~(\ref{e}) or $e\,p_{\rm mob}$ in Eq.~(\ref{eTT}), decreases, while the total compensating charge, and hence the domain configuration, is preserved. With $E_m=1.2$~eV and $\tau(130\,^\circ\mathrm{C})\approx0.4$~h, the extrapolated time constant at 20~$^\circ$C is about 20 years, in line with the estimate in Ref.~\cite{Werner1} that the domain wall conductivity persists for years at room temperature. Upon cooling, the ionic configuration established at high temperature is therefore effectively frozen in, resulting in a persistent reduction in conductivity. Overall, the irreversible loss does not reflect a structural failure of the domain walls, but a thermally driven conversion of part of the free-carrier compensation into ionic and trapped compensation that is retained after cooling.

\section{Conclusion}
We have investigated the temperature-dependent transport of HH and TT domain walls in MgO-doped and congruent \textit{x}-cut LNOI between 20 and 160~$^\circ$C. In both compositions, HH domain walls exhibit higher room-temperature conductivity than TT domain walls. The low-temperature activation energies of HH domain walls are 0.311 and 0.322~eV in MgO-doped and congruent LNOI, respectively, whereas TT domain walls exhibit larger activation energies of 0.436 and 0.467~eV over the full measured range. the HH domain wall conductivity is strongly suppressed above 120~$^\circ$C, while the TT  domain wall conductivity increases monotonically throughout the heating measurements. First-principles calculations reveal opposite band bending that favors electron accumulation at HH domain walls and hole accumulation at TT domain walls. The more spatially extended Nb-$d$ states at HH domain walls and more strongly localized O-$p$ states at TT domain walls are consistent with the observed difference in activation energies. A semiquantitative analysis shows that polarization softening reduces the compensating charge density by only 1.887\% between 120 and 160~$^\circ$C and therefore cannot account for the pronounced HH conductivity suppression. Thermally activated redistribution of compensating charges and mobile ionic defects, most likely Li vacancies and protons, provides a plausible explanation by reducing the mobile electron contribution to screening or disrupting the conducting channel. This interpretation is consistent with the irreversible conductivity loss after thermal cycling despite preservation of the domain structure. These findings provide a basis for further understanding temperature-dependent charge transport at conducting domain walls and offer guidance for the design of domain wall-based electronic devices in LN thin films.

\section*{acknowledgement}
This work is supported by 
the National Key Research and Development Program of China (Grant No.~2022YFA1404604), and
the National Natural Science Foundation of China (NSFC) (Grant No.~12134007).

\bibliographystyle{apsrev4-2}
\bibliography{ref}

\end{document}